\documentclass[english,reprint,aps,amsmath,amssymb,prl,superscriptaddress,floatfix]{revtex4-2}
\usepackage[T1]{fontenc}
\usepackage[utf8]{inputenc}
\usepackage{color}
\usepackage{array}
\usepackage{float}
\usepackage{multirow}
\usepackage{varwidth}
\usepackage{amsmath}
\usepackage{amssymb}
\usepackage{graphicx}

\makeatletter

\providecommand{\tabularnewline}{\\}
\newenvironment{cellvarwidth}[1][t]
    {\begin{varwidth}[#1]{\linewidth}}
    {\@finalstrut\@arstrutbox\end{varwidth}}

\usepackage[colorlinks,linkcolor=red,anchorcolor=blue,citecolor=green]{hyperref}
\makeatletter
\let\ps@titlepage\ps@plain
\makeatother
\AtBeginDocument{\pagestyle{plain}}
\AtBeginDocument{%
}

\makeatother

\usepackage{babel}
\begin{document}
\title{Quantum theory of second-order electromagnetic responses of Bloch
electrons}
\author{Chenxi Ding}
\affiliation{Anhui Key Laboratory of Low-Energy Quantum Materials and Devices,
High Magnetic Field Laboratory, HFIPS, Chinese Academy of Sciences,
Hefei, Anhui 230031, China}
\affiliation{Department of Physics, University of Science and Technology of China,
Hefei 230026, P.R. China}
\author{Guoao Yang}
\affiliation{Anhui Key Laboratory of Low-Energy Quantum Materials and Devices,
High Magnetic Field Laboratory, HFIPS, Chinese Academy of Sciences,
Hefei, Anhui 230031, China}
\affiliation{Department of Physics, University of Science and Technology of China,
Hefei 230026, P.R. China}
\author{Tao Qin}
\email{taoqin@ahu.edu.cn}

\affiliation{School of Physics, Anhui University, Hefei, Anhui 230601, P.R. China}
\author{Jianhui Zhou}
\email{jhzhou@hmfl.ac.cn}

\affiliation{Anhui Key Laboratory of Low-Energy Quantum Materials and Devices,
High Magnetic Field Laboratory, HFIPS, Chinese Academy of Sciences,
Hefei, Anhui 230031, China}
\begin{abstract}
Nonlinear electronic transport provides us with an effective probe
to the quantum geometry of Bloch electrons. However, there are some
controversies among these semiclassical wave-packet theory and various
quantum formulations of nonlinear electromagnetic response properties,
hindering the unambiguous identification of the nature of the transport
signatures. Thus, a systematic microscopic investigation of nonlinear
electromagnetic responses and its nature of the quantum geometry remains
largely elusive. Here, using the Matsubara Green's functions method,
we systematically derive the second-order electric-field response
(EE) and the bilinear electric- and magnetic-field response (EB) of
generic multiband systems on the same footing, and separate the conductivities
regarding of the powers of the relaxation-time $\tau$ in the direct-current
and weak impurity-scattering limits. We could well reproduce the previous
key results of both EE and bilinear EB responses. Remarkably, we find
a new intrinsic EB response of the product of inverse effective-mass
tensors near the Fermi surface. We demonstrate our key findings in
two presentative materials: the two-dimensional $d$-wave altermagnets
and the two-dimensional tilted Dirac model and highlight the roles
of distinct quantum geometric quantities. Thus, our work provides
a proper theoretical basis for the second-order nonlinear electromagnetic
transports associated with the quantum geometry in various quantum
materials.
\end{abstract}
\maketitle

\section{Introduction}

Nonlinear electromagnetic responses of Bloch electrons encode the
essence of both the band dispersion and the quantum geometry of wave
functions~\citep{XiaoD2010RMP,NagaosaN2010RMP,DuZZ2021NC}, inspiring
a series of experimental progresses in variety of quantum materials
~\citep{GaoA2023S,WangN2023N,Ye2023PRL,WangL2024PRL,JiangC2026PRL}.
The former enters the conductivity through quantities such as the
group velocity and effective mass, whereas the latter is characterized
by geometric quantities such as the Berry curvature, quantum metric,
orbital magnetic moment, and their derivatives~\citep{TörmäP2023PRL,YuJ2025NQM}.
It has been shown that the electric-field-induced positional shift
of a wave packet and the resulting correction to the Berry curvature
can generate the intrinsic nonlinear Hall responses, independent of
the relaxation time~\citep{GaoY2014PRL,GaoY2019FP}. Meanwhile, the
Berry-curvature dipole can generate an extrinsic nonlinear Hall conductivity
proportional to the relaxation time $\tau$~\citep{SodemannI2015PRL}.
Recently, several quantum formalisms of nonlinear electromagnetic
responses predict some extra effects \citep{ParkerDE2019PRB,ShibataJ2026PRB}
such as momentum gradient of the single-band quantum metric~\citep{UlrichY2026PRB}
and the pure band-dispersion terms~\citep{GuoZ2026PRL}. Moreover,
some significant efforts have been devoted to the relations and discrepancies
between the results from the semiclassical and quantum methods \citep{JiaJ2024PRB}
or from different gauges (length gauge, velocity gauge) \citep{AhmadS2026PRB}.

The bilinear EB response provides another class of transport channels
for probing the rich electronic quantum geometry of solids. Interestingly,
within the semiclassical theory, the magnetic-field-induced Berry
curvature and orbital magnetic moment has been shown to generate intrinsic
Hall currents~\citep{GaoY2014PRL,GaoY2019FP}, in contrast to the
conventional Hall current linear in or quadratic in the relaxation
time \citep{KönyeV2021PRR}. Recently, some calculations of the bilinear
EB response are carried out in the ideal linear two-band Dirac model
\citep{ZhangA2025PRB}. However, the microscopic derivation of both
the EE and EB responses of the generic multiple Bloch bands on the
same footing is still challenging. In fact, the discrepancies among
different quantum formulations also prevent the proper understanding
the quantum geometric nature of experimental results, calling for
a thorough investigation.

In this work, we derive the EE and EB dc conductivities of multiband
Bloch systems from a unified second-order vector-potential response
function in the weak impurity-scattering limit with constant broadening.
We separate contributions against the powers of the relaxation-time
and recover some typical results of both EE and EB responses from
both the semiclassical and quantum formalisms. Notably, we find the
intrinsic EB response is determined by products of inverse effective-mass
tensors of electrons near the Fermi surface rather than the ordinary
Hall current with the Fermi sea nature. We calculate the EE- and EB-type
Hall conductivities in the two-dimensional (2D) $d$-wave altermagnets
and tilted Dirac fermions and discuss the roles of distinct quantum
geometric quantities.

The remainder of the paper is organized as follows. In Sec. \ref{sec:TheoFram},
we briefly introduce the general formalism based on the Matsubara
Green's functions method for the second-order electromagnetic responses.
In Sec. \ref{sec:SOEMR}, we present the main results and make comparison
with previous relevant results. Section \ref{sec:Examples} shows
the EE and EF responses in two presentative materials and highlight
the role of quantum geometric quantities. Finally, we draw some conclusions
and make brief discussions.

\section{Theoretical framework}\label{sec:TheoFram}

We derive the EE and EB conductivities in the weak impurity-scattering
limit in which the small broadening of the Fermi surface caused by
disorders and phonons~\citep{MahanGD2000}. We work in the velocity
gauge, where the external fields enter through the vector potential;
in the adiabatic dc limit this formulation is equivalent to the length-gauge
(position-operator) description~\citep{AhmadS2026PRB}, provided
the same retarded continuation is used for all external frequencies.
Both the EE and EB conductivities are extracted from the second-order
vector-potential response simultaneously. Specifically, the second-order
current is written as 
\begin{equation}
j^{(2)}_{a}=\sigma^{EE}_{abc}E_{b}E_{c}+\sigma^{EB}_{abc}B_{b}E_{c},
\end{equation}
where $\sigma^{EE}_{abc}$ is the conductivity of the second-order
electric-field response, $\sigma^{EB}_{abc}$ is the magnetic-field
correction to the electric-field response, and repeated Cartesian
indices are summed over. We denote the wave vector and frequency of
the $i$th external field by $\boldsymbol{i}=(\boldsymbol{q}_{i},\omega_{i})$,
and take its vector potential in the plane-wave form $\boldsymbol{A}(\boldsymbol{i})=\boldsymbol{A}e^{i(\boldsymbol{q}_{i}\cdot\boldsymbol{r}-\omega_{i}t)}$,
where $\boldsymbol{A}$ is the vector-potential amplitude.

\begin{figure}[htbp]
\centering
\begin{centering}
\includegraphics[width=0.98\columnwidth]{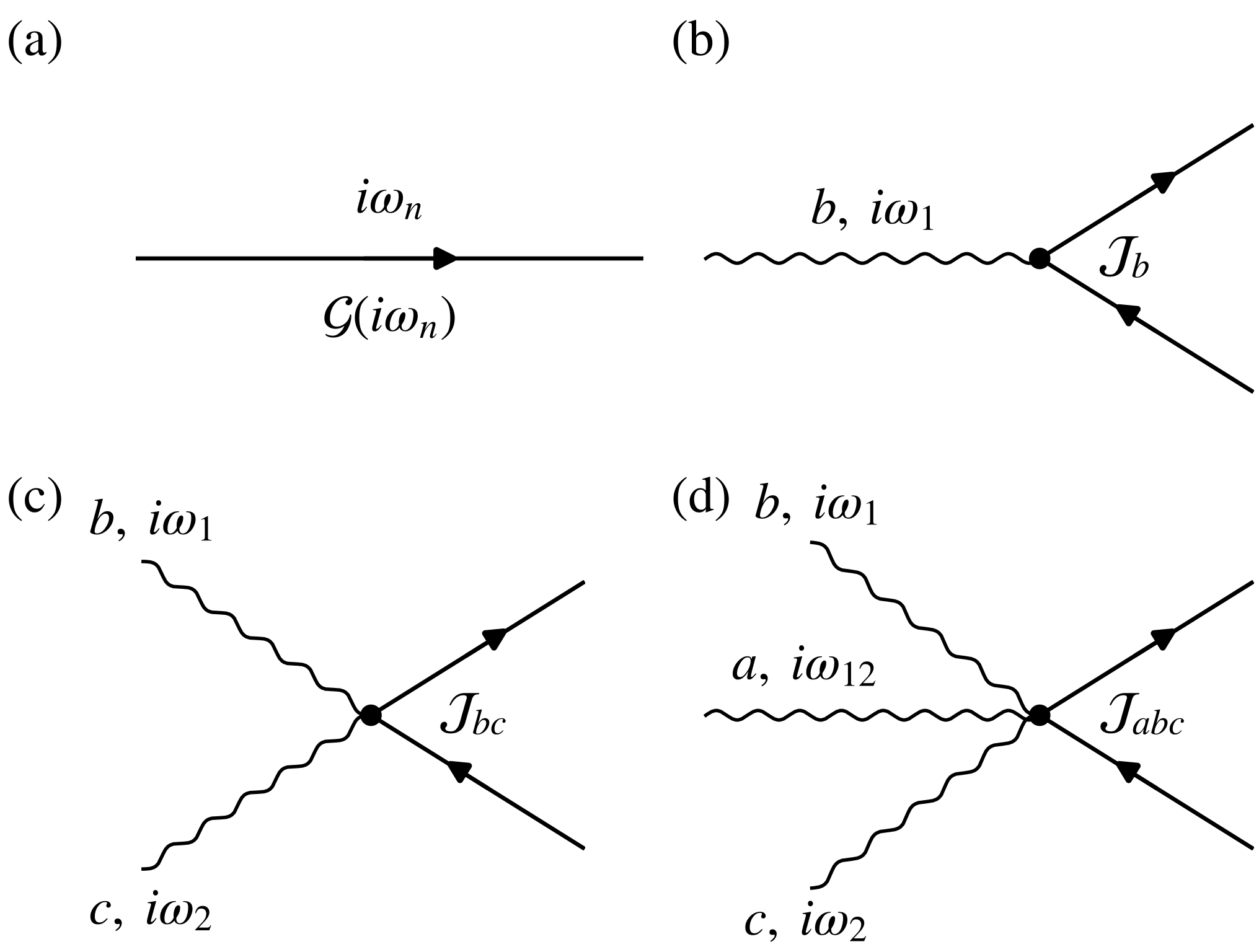}
\par\end{centering}
\caption{Feynman diagram rules. (a) The solid line with an arrow denotes the
electron propagator, $\mathcal{G}(i\omega_{n})=\left[i\omega_{n}-H_{0}/\hbar-\Sigma\right]^{-1}$
is the electron propagator, $i\omega_{n}$ is the Matsubara frequency,
and $\Sigma$ is the electron self-energy. (b)--(d) Wavy lines denote
external legs representing external fields or the output current,
and solid dots denote the vertices $\mathcal{J}_{a}$, $\mathcal{J}_{ab}$,
and $\mathcal{J}_{abc}$, corresponding to the first, second, and
third momentum derivatives of the Hamiltonian. Momentum arguments
are omitted, and the full vertex expressions are given in the Appendix.}\label{fig:rule}
\end{figure}

We derive the second-order response function using imaginary-time
perturbation theory based on Matsubara Green's functions~\citep{MichishitaY2021PRB}.
Introducing the vector potential through minimal coupling and expanding
the Hamiltonian and current operator in the vector potential yield
the propagator and vertices shown in Fig.~\ref{fig:rule}. The vertices
$\mathcal{J}_{a}$, $\mathcal{J}_{ab}$, and $\mathcal{J}_{abc}$
correspond to the first, second, and third momentum derivatives of
the Hamiltonian, respectively~\citep{DuZZ2021NC}.

\begin{figure}[htbp]
\centering
\begin{centering}
\includegraphics[width=0.98\columnwidth]{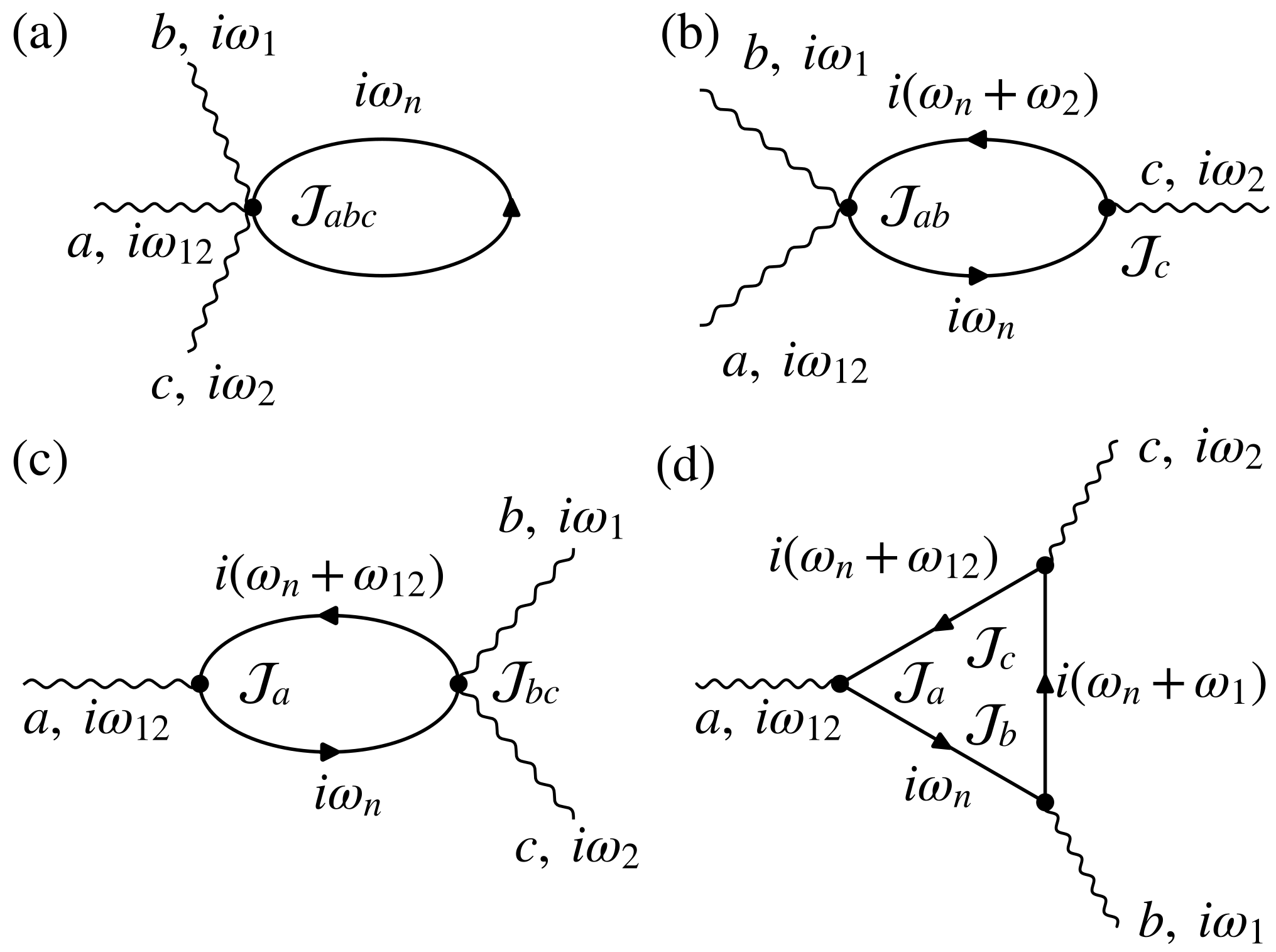}
\par\end{centering}
\caption{Feynman diagrams for the second-order vector-potential response. Only
frequencies are indicated, and momentum labels are omitted. The two
input external legs carry the external-field input frequencies $i\omega_{1}$
and $i\omega_{2}$, respectively, the output frequency is $i(\omega_{1}+\omega_{2})$,
and $i\omega_{n}$ is the Matsubara frequency summed over internally.
$a$ is the current index, and $b,c$ are the indices of the two input
fields. Each diagram shows only one input ordering, and the full response
also includes the external-field exchange term $(b,1)\leftrightarrow(c,2)$.}\label{fig:Feynman}
\end{figure}

Collecting the connected contributions at second order in the vector
potential using Wick's theorem yields the Feynman diagrams shown in
Fig.~\ref{fig:Feynman}. Diagrams (a), (b), and (c) represent higher-order
diamagnetic contributions, whereas diagram (d) represents the paramagnetic
contribution. Only one input ordering is shown, and the full response
also includes the contributions obtained by the exchange $(b,1)\leftrightarrow(c,2)$.
The overall sign, combinatorial factors, and symmetrization convention
of the response function are given in the Appendix.

Combining the Feynman diagrams in Fig.~\ref{fig:Feynman} with their
input-exchange terms and performing the internal frequency summation
and analytic continuation yield the full retarded response function
with the generic wave vectors and frequencies
\begin{equation}
\Pi^{(2)}_{abc}=\Pi^{(2)}_{D,abc}+\Pi^{(2)}_{P,abc},
\end{equation}
with the diamagnetic part

\begin{align}
\Pi^{(2)}_{D,abc} & =\frac{-e^{3}}{32\hbar^{4}}\int^{\infty}_{-\infty}\frac{d\omega}{2\pi i}f(\omega)\sum^{\boldsymbol{k}}\mathrm{Tr}\left[2\mathfrak{J}_{ab}(\boldsymbol{k},\boldsymbol{q}_{12})\right.\nonumber \\
 & \times\mathcal{G}^{R}(\boldsymbol{k}+\boldsymbol{q}_{2},\omega+\omega_{2})\mathfrak{J}_{c}(\boldsymbol{k},\boldsymbol{q}_{2})\mathfrak{A}(\boldsymbol{k},\omega)\nonumber \\
 & +2\mathfrak{J}_{ab}(\boldsymbol{k},\boldsymbol{q}_{12})\mathfrak{A}(\boldsymbol{k}+\boldsymbol{q}_{2},\omega)\mathfrak{J}_{c}(\boldsymbol{k},\boldsymbol{q}_{2})\mathcal{G}^{A}(\boldsymbol{k},\omega-\omega_{2})\nonumber \\
 & +\mathfrak{J}_{a}(\boldsymbol{k},\boldsymbol{q}_{12})\mathcal{G}^{R}(\boldsymbol{k}+\boldsymbol{q}_{12},\omega+\omega_{12})\mathfrak{J}_{bc}(\boldsymbol{k}+\boldsymbol{q}_{1},\boldsymbol{q}_{2})\mathfrak{A}(\boldsymbol{k},\omega)\nonumber \\
 & +\mathfrak{J}_{a}(\boldsymbol{k},\boldsymbol{q}_{12})\mathfrak{A}(\boldsymbol{k}+\boldsymbol{q}_{12},\omega)\mathfrak{J}_{bc}(\boldsymbol{k}+\boldsymbol{q}_{1},\boldsymbol{q}_{2})\mathcal{G}^{A}(\boldsymbol{k},\omega-\omega_{12})\nonumber \\
 & \left.+\hbar\mathfrak{J}_{abc}(\boldsymbol{k},\boldsymbol{q}_{12})\mathfrak{A}(\boldsymbol{k},\omega)\right]+((b,1)\leftrightarrow(c,2)),\label{eq:diGF}
\end{align}
and the paramagnetic part

\begin{align}
\Pi^{(2)}_{P,abc} & =\frac{-e^{3}}{16\hbar^{5}}\int^{\infty}_{-\infty}\frac{d\omega}{2\pi i}f(\omega)\sum^{\boldsymbol{k}}\mathrm{Tr}\left[\mathfrak{J}_{a}(\boldsymbol{k},\boldsymbol{q}_{12})\right.\nonumber \\
 & \mathcal{G}^{R}(\boldsymbol{k}+\boldsymbol{q}_{12},\omega+\omega_{12})\mathfrak{J}_{b}(\boldsymbol{k}+\boldsymbol{q}_{2},\boldsymbol{q}_{1})\nonumber \\
 & \mathcal{G}^{R}(\boldsymbol{k}+\boldsymbol{q}_{2},\omega+\omega_{2})\mathfrak{J}_{c}(\boldsymbol{k},\boldsymbol{q}_{2})\mathfrak{A}(\boldsymbol{k},\omega)\nonumber \\
 & +\mathfrak{J}_{a}(\boldsymbol{k},\boldsymbol{q}_{12})\mathcal{G}^{R}(\boldsymbol{k}+\boldsymbol{q}_{12},\omega_{1}+\omega)\mathfrak{J}_{b}(\boldsymbol{k}+\boldsymbol{q}_{2},\boldsymbol{q}_{1})\nonumber \\
 & \mathfrak{A}(\boldsymbol{k}+\boldsymbol{q}_{2},\omega)\mathfrak{J}_{c}(\boldsymbol{k},\boldsymbol{q}_{2})\mathcal{G}^{A}(\boldsymbol{k},\omega-\omega_{2})+\mathfrak{J}_{a}(\boldsymbol{k},\boldsymbol{q}_{12})\nonumber \\
 & \mathfrak{A}(\boldsymbol{k}+\boldsymbol{q}_{12},\omega)\mathfrak{J}_{b}(\boldsymbol{k}+\boldsymbol{q}_{2},\boldsymbol{q}_{1})\mathcal{G}^{A}(\boldsymbol{k}+\boldsymbol{q}_{2},\omega-\omega_{1})\nonumber \\
 & \left.\mathfrak{J}_{c}(\boldsymbol{k},\boldsymbol{q}_{2})\mathcal{G}^{A}(\boldsymbol{k},\omega-\omega_{12})\right]+((b,1)\leftrightarrow(c,2))\label{eq:paGF}
\end{align}
where we have introduced these notations for current vertexes $\mathfrak{J}_{\alpha}(\boldsymbol{k},\boldsymbol{Q})=\mathcal{J}_{\alpha}(\boldsymbol{k})+\mathcal{J}_{\alpha}(\boldsymbol{k}+\boldsymbol{Q})$,
$\mathfrak{J}_{\alpha\beta}(\boldsymbol{k},\boldsymbol{Q})=\left(\mathcal{J}_{\alpha\beta}(\boldsymbol{k})+\mathcal{J}_{\alpha\beta}(\boldsymbol{k}-\boldsymbol{q}_{1})\right)+(\boldsymbol{k}\rightarrow\boldsymbol{k}+\boldsymbol{Q})$
and $\mathfrak{J}_{\alpha\beta\gamma}(\boldsymbol{k},\boldsymbol{Q})=\left(\mathcal{J}_{\alpha\beta\gamma}(\boldsymbol{k})+2\mathcal{J}_{\alpha\beta\gamma}(\boldsymbol{k}-\boldsymbol{q}_{1})+\mathcal{J}_{\alpha\beta\gamma}(\boldsymbol{k}-\boldsymbol{q}_{12})\right)+(\boldsymbol{k}\rightarrow\boldsymbol{k}+\boldsymbol{Q})$.\textcolor{black}{{}
$\mathfrak{A}(\boldsymbol{k},\omega)=\mathcal{G}^{R}(\boldsymbol{k},\omega)-\mathcal{G}^{A}(\boldsymbol{k},\omega)$
is the spectral density function with $\omega_{12}=\omega_{1}+\omega_{2}$}
and $\boldsymbol{q}_{12}=\boldsymbol{q}_{1}+\boldsymbol{q}_{2}$.
When extracting the dc conductivity from this response, the full response
must satisfy the constraint that a static, spatially uniform pure-gauge
vector potential produces no transport current \citep{Zhou2013CPL}.
Therefore, in the dc limit, the unphysical terms with negative powers
of frequency that arise when converting the vector-potential response
into the electric-field response must cancel in the sum of all diagrams.
This constraint applies to the full response function and does not
require the contribution of each individual diagram to be finite~\citep{MichishitaY2021PRB}.
It should be noted that our starting point of Eq. (\ref{eq:diGF})
and Eq. (\ref{eq:paGF}) could be reduced to the previous EE responses
after setting $\boldsymbol{q}_{1},\boldsymbol{q}_{2}\rightarrow0$
\citep{ParkerDE2019PRB}.

The EE and EB conductivities are then determined by the different
field structures in the full response. The electromagnetic fields
and the vector potential satisfy 
\begin{equation}
\boldsymbol{E}(\boldsymbol{i})=i\omega_{i}\boldsymbol{A}(\boldsymbol{i}),\ \boldsymbol{B}(\boldsymbol{i})=i\boldsymbol{q}_{i}\times\boldsymbol{A}(\boldsymbol{i}).
\end{equation}
Therefore, the EE response corresponds to the coefficient of $(i\text{\ensuremath{\omega_{1}})}(i\omega_{2})$,
whereas the EB response corresponds to the curl components of $(i\text{\ensuremath{q_{1}})}(i\omega_{2})$
and $(i\text{\ensuremath{\omega_{1}})}(iq_{2})$ that form the magnetic
field. In the dc limit, for the EE response, we first set the external-field
wave vectors to zero, $\boldsymbol{q}_{1},\boldsymbol{q}_{2}\rightarrow0$,
and then perform a low-frequency expansion of the response function
to extract the $\omega_{1}\omega_{2}$ term. For the EB response,
we first extract the coefficients linear in the wave vectors at finite
frequency and then take the low-frequency limit to extract the mixed
terms $\text{\ensuremath{q_{1}\omega_{2}}}$ and $\text{\ensuremath{\omega_{1}q_{2}}}$.
Retaining both external-field orderings, the corresponding conductivities
are
\begin{equation}
\sigma^{EE}_{abc}=-\mathrm{lim}_{DC}\frac{\Pi^{(2)}_{abc}(1,2)}{\omega_{1}\omega_{2}}
\end{equation}
 and 
\begin{equation}
\sigma^{EB}_{abc}=-\frac{1}{2}\epsilon_{bdf}\mathrm{lim}_{DC}\left(\frac{1}{\omega_{2}}\frac{\partial\Pi^{(2)}_{afc}(1,2)}{\partial q_{1,d}}+\frac{1}{\omega_{1}}\frac{\partial\Pi^{(2)}_{acf}(1,2)}{\partial q_{2,d}}\right),\label{eq:defEB}
\end{equation}
where $\epsilon_{bdf}$ is the fully antisymmetric tensor and $\mathrm{lim}_{DC}$
denotes the dc limit in which the wave vectors are taken to zero before
the frequencies are taken to zero. The two exchange terms in Eq.~(\ref{eq:defEB})
are both retained so that the EB conductivity is symmetric under the
exchange of the two external fields.

We introduce impurity scattering through the single-particle self-energy
correction. In the weak impurity-scattering limit, we neglect the
band corrections due to the real part of the self-energy and approximate
its imaginary part by a constant $-\Delta$, independent of frequency,
momentum, and band index. The corresponding retarded Green's function
is~\citep{MahanGD2000,UlrichY2026PRB} $\mathcal{G}^{R}_{n}(\boldsymbol{k},\omega)=\frac{1}{\omega-\omega_{n,\boldsymbol{k}}+i\Delta},$
where $\omega$ is the frequency, $\omega_{n,\boldsymbol{k}}=\varepsilon_{n,\boldsymbol{k}}/\hbar$,
$\varepsilon_{n,\boldsymbol{k}}$ is the electron energy in band $n$
at wave vector $\boldsymbol{k}$, and $\tau$ is the scattering relaxation
time and $\Delta=1/2\tau$. After performing the spectral integrals
of the Green's functions, we carry out a weak-scattering expansion
in $\Delta=1/2\tau$, retaining the contributions of orders $\tau^{0}$,
$\tau$, and $\tau^{2}$ as
\begin{equation}
\sigma\approx\sigma^{\tau^{0}}+\sigma^{\tau}+\sigma^{\tau^{2}}.
\end{equation}
 The intrinsic part $\sigma^{\tau^{0}}$ has no explicit dependence
on the relaxation time, which may depend on the treatments of dissipation~\citep{GuoZ2026PRL}.

\section{Second-order electromagnetic responses}\label{sec:SOEMR}

\subsection{Second-order electric response}\label{subsec:EE}

The EE conductivity of order $\tau^{0}$ contains geometric and pure
band-dispersion contributions, but the latter can be eliminated by
the Hall projection. We first present the conductivities at each order
in the relaxation time and then discuss the projection. The contribution
of order $\tau^{2}$ is the nonlinear Drude contribution, 
\begin{align}
\sigma^{EE,\tau^{2}}_{abc} & =\tau^{2}\frac{e^{3}}{\hbar^{3}}\sum^{\boldsymbol{k}}_{n}f_{n,\boldsymbol{k}}\partial_{abc}\varepsilon_{n,\boldsymbol{k}},
\end{align}
where we adopt the charge-sign convention $e=-\left|e\right|$, $f_{n,\boldsymbol{k}}=f(\varepsilon_{n,\boldsymbol{k}})$
is the Fermi distribution function of Bloch electrons in band $n$
at wave vector $\boldsymbol{k}$, and $\partial_{a}$ denotes a momentum
partial derivative as $\partial_{a}=\partial/\partial k_{a}$ and
$\partial_{abc}=\partial_{a}\partial_{b}\partial_{c}$. This term
is determined solely by the band dispersion, is fully symmetric in
its three tensor indices, and represents a dissipative conductivity.
Either time-reversal symmetry or spatial-inversion symmetry alone
makes this term vanish, whereas combined $PT$ symmetry does not forbid
it.

The contribution linear in $\tau$ corresponds to the Berry-curvature-dipole
contribution~\citep{SodemannI2015PRL}, 
\begin{align}
\sigma^{EE,\tau}_{abc} & =-\tau\frac{e^{3}}{2\hbar^{2}}\sum^{\boldsymbol{k}}_{n}f_{n,\boldsymbol{k}}\left(\partial_{c}\Omega^{ab}_{n}+\partial_{b}\Omega^{ac}_{n}\right),
\end{align}
where $\Omega^{ab}_{n}=-2\mathrm{Im}\sum_{m\neq n}A^{a}_{nm}A^{b}_{mn}$
is the single-band Berry curvature and $A^{a}_{nm}=\left\langle u_{n,\boldsymbol{k}}\mid i\partial_{a}u_{m,\boldsymbol{k}}\right\rangle $
is the interband Berry connection \citep{XiaoD2010RMP}. This term
satisfies $E_{a}\sigma^{EE,\tau}_{abc}E_{b}E_{c}=0$, i.e., it describes
a current perpendicular to the electric field, and produces a nonlinear
dissipationless Hall current. It can exist in systems with time-reversal
symmetry but is forbidden by spatial-inversion symmetry or combined
$PT$ symmetry.

Importantly, the conductivity of order $\tau^{0}$ contains both quantum
geometric and pure band-dispersion contributions, 
\begin{align}
\sigma^{EE,\tau^{0}}_{abc} & =\frac{e^{2}}{2}\sum^{\boldsymbol{k}}_{n}f^{(1)}_{n,\boldsymbol{k}}\left(2\upsilon^{a}_{n}G^{bc}_{n}-\upsilon^{c}_{n}G^{ab}_{n}-\upsilon^{b}_{n}G^{ac}_{n}-\frac{e}{\hbar}\partial_{a}g^{bc}_{n}\right)\nonumber \\
 & +\frac{e^{3}}{24\hbar}\sum^{\boldsymbol{k}}_{n}f^{(2)}_{n,\boldsymbol{k}}\partial_{abc}\varepsilon_{n,\boldsymbol{k}},
\end{align}
where $f^{(r)}_{n,\boldsymbol{k}}=\partial^{r}f(\varepsilon_{n,\boldsymbol{k}})/\partial\varepsilon^{r}_{n,\boldsymbol{k}}$
denotes the $r$-th energy derivative of the Fermi distribution function,
$\upsilon^{a}_{n}=\hbar^{-1}\partial_{a}\varepsilon_{n,\boldsymbol{k}}$
is the electron velocity in band $n$, $G^{ab}_{n}=-2e\mathrm{Re}\sum_{m\neq n}(A^{a}_{nm}A^{b}_{mn})/\varepsilon_{nm}$
is the Berry-connection polarizability~\citep{GaoY2019FP,LiuH2021PRL},
$g^{ab}_{n}=\mathrm{Re}\sum_{m\neq n}A^{a}_{nm}A^{b}_{mn}$ is the
single-band quantum metric~\citep{YuJ2025NQM}, and $\varepsilon_{nm}=\varepsilon_{n,\boldsymbol{k}}-\varepsilon_{m,\boldsymbol{k}}$
is the energy difference. The first line of the conductivity of order
$\tau^{0}$ contains the Berry-connection polarizability and the quantum-metric
gradient and is determined by the geometry of the Bloch states~\citep{GaoY2014PRL}.
The second term is a pure band-dispersion contribution that shares
the same momentum integration kernel with the nonlinear Drude conductivity,
with the Fermi-distribution weight changed from $f_{n,\boldsymbol{k}}$
(Fermi-sea contribution) to $f^{(2)}_{n,\boldsymbol{k}}$ (Fermi-surface
contribution), a property that will allow us to determine this term
from the order $\tau^{2}$ conductivity in Sec.~\ref{subsec:Comparison}.

The key to distinguishing the two types of contributions is the tensor
projection. Subtracting the fully symmetric part from the conductivity
tensor defines the nonlinear Hall conductivity~\citep{OnishiY2024PRX},
\begin{equation}
\sigma^{EE}_{H,abc}=\sigma^{EE}_{abc}-\frac{1}{3}(\sigma^{EE}_{abc}+\sigma^{EE}_{bac}+\sigma^{EE}_{cba}).
\end{equation}
 This part $\sigma^{EE}_{H,abc}$ satisfies $E_{a}\sigma^{EE}_{H,abc}E_{b}E_{c}=0$.
Since $\partial_{abc}\varepsilon_{n,\boldsymbol{k}}$ is fully symmetric
in its three indices, the pure band-dispersion term vanishes under
this projection. Applying the projection to the conductivity of order
$\tau^{0}$ yields 
\begin{align}
\sigma^{EE,\tau^{0}}_{H,abc} & =\frac{e^{2}}{2}\sum^{\boldsymbol{k}}_{n}f^{(1)}_{n,\boldsymbol{k}}\left[\left(2\upsilon^{a}_{n}G^{bc}_{n}-\upsilon^{c}_{n}G^{ab}_{n}-\upsilon^{b}_{n}G^{ac}_{n}\right)\right.\nonumber \\
 & \left.-\frac{e}{3\hbar}\left(2\partial_{a}g^{bc}_{n}-\partial_{b}g^{ac}_{n}-\partial_{c}g^{ab}_{n}\right)\right],\label{eq:NHE}
\end{align}
Therefore, within the approximation used here, the EE Hall conductivity
of order $\tau^{0}$ retains only the Berry-connection polarizability
and quantum-metric-gradient contributions. The corresponding conductivity
is forbidden in systems with time-reversal $T$ or spatial-inversion
symmetry $P$ but is allowed in $PT$-symmetric systems~\citep{LiuH2021PRL}.

\begin{table*}
\centering{}\caption{Comparison of the dc conductivities at order $\tau^{0}$ for EE and
EB in different theories, with the terms separated into quantum-geometric
and pure band-dispersion contributions. In the Wave packet or Liouville
equation row, $\ensuremath{c_{1},c_{2}}$ characterize the weights
of the Berry-connection polarizability terms under different field-induced
energy corrections, corrections to the equilibrium distribution function,
and treatments of relaxation, with the specific values and corresponding
assumptions given in the main text. The semiclassical result corresponds
to $(c_{1},c_{2})=(1,2)$. The Green’s function row lists our Green’s-function
results, and the open-system Schrödinger equation row lists the open-system
results are expressed in our notation.}\label{tab:compare}
\begin{tabular}{ccr@{\extracolsep{0pt}.}lc}
\hline 
Response & Method & \multicolumn{2}{c}{Quantum-geometric contribution} & Pure band-dispersion term\tabularnewline
\hline 
\multirow{3}{*}{EE} & \begin{cellvarwidth}[t]
\centering
Wave packet~\citep{GaoY2014PRL,GaoY2019FP} or\linebreak{}
 Liouville equation~\citep{JiaJ2024PRB,KaplanD2024PRL,DasK2023PRB}
\end{cellvarwidth} & \multicolumn{2}{c}{$\frac{e^{2}}{2}\sum^{\boldsymbol{k}}_{n}f^{(1)}_{n,\boldsymbol{k}}[c_{2}\upsilon^{a}_{n}G^{bc}_{n}-c_{1}(\upsilon^{c}_{n}G^{ab}_{n}+\upsilon^{b}_{n}G^{ac}_{n})]$} & 0\tabularnewline
 & \begin{cellvarwidth}[t]
\centering
Matsurbara Green's function

(This work)
\end{cellvarwidth} & \multicolumn{2}{c}{$\frac{e^{2}}{2}\sum^{\boldsymbol{k}}_{n}f^{(1)}_{n,\boldsymbol{k}}(2\upsilon^{a}_{n}G^{bc}_{n}-\upsilon^{c}_{n}G^{ab}_{n}-\upsilon^{b}_{n}G^{ac}_{n}-\frac{e}{\hbar}\partial_{a}g^{bc}_{n})$} & $\frac{e^{3}}{24\hbar}\sum^{\boldsymbol{k}}_{n}f^{(2)}_{n,\boldsymbol{k}}\partial_{a}\partial_{b}\partial_{c}\varepsilon_{n,\boldsymbol{k}}$\tabularnewline
 & \begin{cellvarwidth}[t]
\centering
Open-system\linebreak{}
 Schrödinger equation~\citep{GuoZ2026PRL}
\end{cellvarwidth} & \multicolumn{2}{c}{$e^{2}\sum^{\boldsymbol{k}}_{n}f^{(1)}_{n,\boldsymbol{k}}(2\upsilon^{a}_{n}G^{bc}_{n}-\upsilon^{c}_{n}G^{ab}_{n}-\upsilon^{b}_{n}G^{ac}_{n}-\frac{e}{\hbar}\partial_{a}g^{bc}_{n})$} & $\frac{e^{3}}{12\hbar}\sum^{\boldsymbol{k}}_{n}f^{(2)}_{n,\boldsymbol{k}}\partial_{a}\partial_{b}\partial_{c}\varepsilon_{n,\boldsymbol{k}}$\tabularnewline
\hline 
\multirow{2}{*}{EB} & Wave packet~\citep{GaoY2014PRL,GaoY2019FP} & \multicolumn{2}{c}{$e^{2}\sum^{\boldsymbol{k}}_{n}f^{(1)}_{n,\boldsymbol{k}}(\upsilon^{a}_{n}F^{cb}_{n}-\upsilon^{c}_{n}F^{ab}_{n}+\frac{1}{\hbar}\Omega^{ac}_{n}m^{b}_{n})$} & 0\tabularnewline
 & \begin{cellvarwidth}[t]
\centering
Matsurbara Green's function

(This work)
\end{cellvarwidth} & \multicolumn{2}{c}{$e^{2}\sum^{\boldsymbol{k}}_{n}f^{(1)}_{n,\boldsymbol{k}}(\upsilon^{a}_{n}F^{cb}_{n}-\upsilon^{c}_{n}F^{ab}_{n}+\frac{1}{\hbar}\Omega^{ac}_{n}m^{b}_{n})$} & $\frac{e^{3}\hbar^{2}}{48}\epsilon_{bdf}\sum^{\boldsymbol{k}}_{n}f^{(2)}_{n,\boldsymbol{k}}(h^{ad}_{n}h^{cf}_{n}-h^{af}_{n}h^{cd}_{n})$\tabularnewline
\hline 
\end{tabular}
\end{table*}

\subsection{Bilinear electromagnetic response}\label{subsec:EB}

Let us turn to the EB response, which Hall part is defined by the
antisymmetric combination of the current index $a$ and the electric-field
index $c$, 
\begin{equation}
\sigma^{EB}_{H,abc}=\frac{1}{2}(\sigma^{EB}_{abc}-\sigma^{EB}_{cba}).
\end{equation}
 We next examine whether the pure band-dispersion term survives this
projection. The contribution of order $\tau^{2}$ is the ordinary
Hall conductivity~\citep{KönyeV2021PRR}, 
\begin{equation}
\sigma^{EB,\tau^{2}}_{abc}=\tau^{2}\frac{e^{3}}{2}\epsilon_{bdf}\sum^{\boldsymbol{k}}_{n}f_{n,\boldsymbol{k}}\left(h^{ad}_{n}h^{cf}_{n}-h^{af}_{n}h^{cd}_{n}\right),
\end{equation}
 where $h^{ab}_{n}=\frac{1}{\hbar^{2}}\partial_{a}\partial_{b}\varepsilon_{n,\boldsymbol{k}}$
is the inverse effective-mass tensor. This term depends only on the
band curvature, is antisymmetric under $a\leftrightarrow c$, and
is not forbidden by spatial-inversion $P$, time-reversal $T$, or
combined $PT$ symmetry.

The extrinsic conductivity of order $\tau$ involves the orbital magnetic
moment and Berry curvature~\citep{KönyeV2021PRR} 
\begin{align}
\sigma^{EB,\tau}_{abc} & =\tau\frac{e^{3}}{\hbar}\sum^{\boldsymbol{k}}_{n}f^{(1)}_{n,\boldsymbol{k}}\left[-\upsilon^{a}_{n}\upsilon^{c}_{n}\Omega^{b}_{n}+\delta_{bc}\upsilon^{a}_{n}\upsilon^{d}_{n}\Omega^{d}_{n}\right.\nonumber \\
 & \left.+\delta_{ab}\upsilon^{c}_{n}\upsilon^{d}_{n}\Omega^{d}_{n}+\frac{1}{e}\left(\upsilon^{c}_{n}\partial_{a}m^{b}_{n}-\hbar h^{ca}_{n}m^{b}_{n}\right)\right],
\end{align}
where $\Omega^{b}_{n}=\frac{1}{2}\epsilon_{bdf}\Omega^{df}_{n}$ is
vector of the Berry curvature, and the orbital magnetic moment is
given as $m^{b}_{n}=\frac{ie}{2\hbar}\epsilon_{bdf}\left\langle \partial_{d}u_{n,\boldsymbol{k}}\right|(H(\boldsymbol{k})-\varepsilon_{n,\boldsymbol{k}})\left|\partial_{f}u_{n,\boldsymbol{k}}\right\rangle $~\citep{XiaoD2010RMP}.
This term $\sigma^{EB,\tau}_{abc}$ is symmetric under $a\leftrightarrow c$
and represents a dissipative conductivity. It is forbidden by time-reversal
symmetry $T$ or combined $PT$ symmetry but is allowed by the spatial-inversion
symmetry.

The conductivity of order $\tau^{0}$ is 
\begin{align}
\sigma^{EB,\tau^{0}}_{abc} & =e^{2}\sum^{\boldsymbol{k}}_{n}f^{(1)}_{n,\boldsymbol{k}}\left(\upsilon^{a}_{n}F^{cb}_{n}-\upsilon^{c}_{n}F^{ab}_{n}+\frac{1}{\hbar}\Omega^{ac}_{n}m^{b}_{n}\right)\label{eq:EBtau0}\\
 & +\frac{e^{3}\hbar^{2}}{48}\epsilon_{bdf}\sum^{\boldsymbol{k}}_{n}f^{(2)}_{n,\boldsymbol{k}}\left(h^{ad}_{n}h^{cf}_{n}-h^{af}_{n}h^{cd}_{n}\right),\label{eq:EBtau02}
\end{align}
 where the coefficient $F^{ab}_{n}$ defined with the magnetic-field-induced
positional shift of the wave packet in band $n$~~\citep{GaoY2014PRL,GaoY2019FP}
as $a^{a}_{n}=F^{ab}_{n}B_{b}$ with 
\begin{align}
F^{ab}_{n} & =\frac{e}{\hbar}\epsilon_{bdf}\sum_{m\neq n}\mathrm{Re}\Biggl\{\frac{A^{a}_{nm}}{\varepsilon_{nm}}\Biggl[i\sum_{l\neq n,m}\varepsilon_{ml}A^{d}_{ml}A^{f}_{ln}\nonumber \\
 & +\hbar\left(\upsilon^{d}_{m}+\upsilon^{d}_{n}\right)A^{f}_{mn}\Biggr]\Biggr\}+\frac{1}{2}\frac{e}{\hbar}\epsilon_{bdf}\partial_{d}g^{fa}_{n}.
\end{align}
 The first line of the conductivity of order $\tau^{0}$ in Eq.~(\ref{eq:EBtau0})
contains the magnetic-field-induced positional shift coefficient and
the coupling between the Berry curvature and orbital magnetic moment,
corresponding to the geometric contributions in semiclassical theory
\citep{GaoY2014PRL,GaoY2019FP}. The second line in Eq.~(\ref{eq:EBtau02})
contains only products of inverse effective-mass tensors and is the
pure band-dispersion term first obtained in this work.

We have a couple of remarks in order. Firstly, the distinction of
conductivities at different orders of $\tau$ can be seen directly
from the response kernel: the pure band-dispersion term of order $\tau^{0}$
and the ordinary Hall conductivity of order $\tau^{2}$ contain the
same products of inverse effective-mass tensors, with the weight changed
from $f_{n,\boldsymbol{k}}$ to $f^{(2)}_{n,\boldsymbol{k}}$. The
second energy derivative of the Fermi distribution function makes
this term sensitive to changes in the transport weight with filling,
and Sec.~\ref{subsec:Comparison} will express this property as an
exact relation involving chemical-potential derivatives.

Secondly, exchanging the current and electric-field indices reverses
the sign of the pure band-dispersion kernel: $h^{cd}_{n}h^{af}_{n}-h^{cf}_{n}h^{ad}_{n}=-\left(h^{ad}_{n}h^{cf}_{n}-h^{af}_{n}h^{cd}_{n}\right)$.
Therefore, the pure band-dispersion part of the conductivity satisfies
$\sigma^{EB,\tau^{0}}_{abc,dis}=-\sigma^{EB,\tau^{0}}_{cba,dis}$,
corresponding to a current perpendicular to the electric field. The
geometric terms are likewise antisymmetric under $a\leftrightarrow c$.
Neither type of contribution is forbidden by $P$, $T$, or $PT$
symmetry.

In comparison, the pure band-dispersion terms in EE and EB behave
differently under the Hall projection: the fully symmetric part in
EE is eliminated, whereas the antisymmetric part in EB is retained.
This difference indicates that, within the approximation used here,
identifying geometric contributions to transport at order $\tau^{0}$
requires consideration of the tensor structure of the specific response
channel. The next subsection compares how different theories treat
each term and uses the corresponding conductivity of order $\tau^{2}$
to determine the pure band-dispersion contribution quantitatively.

\subsection{ Comparison with existing theories}\label{subsec:Comparison}

This subsection uses Table~\ref{tab:compare} to discuss how different
treatments of relaxation affect the composition of the conductivity
at order $\tau^{0}$ and to distinguish quantum-geometric contributions
from pure band-dispersion contributions. The results at orders $\tau^{2}$
and $\tau$ for both responses agree with semiclassical theory~\citep{GaoY2014PRL,GaoY2019FP}.
At order $\tau^{0}$, it is necessary both to compare the weights
of the geometric terms and to distinguish contributions determined
solely by the energy spectrum. Below, we compare the theoretical approaches
listed in Table~\ref{tab:compare}. 
\begin{figure}
\centering{}\includegraphics[scale=0.9]{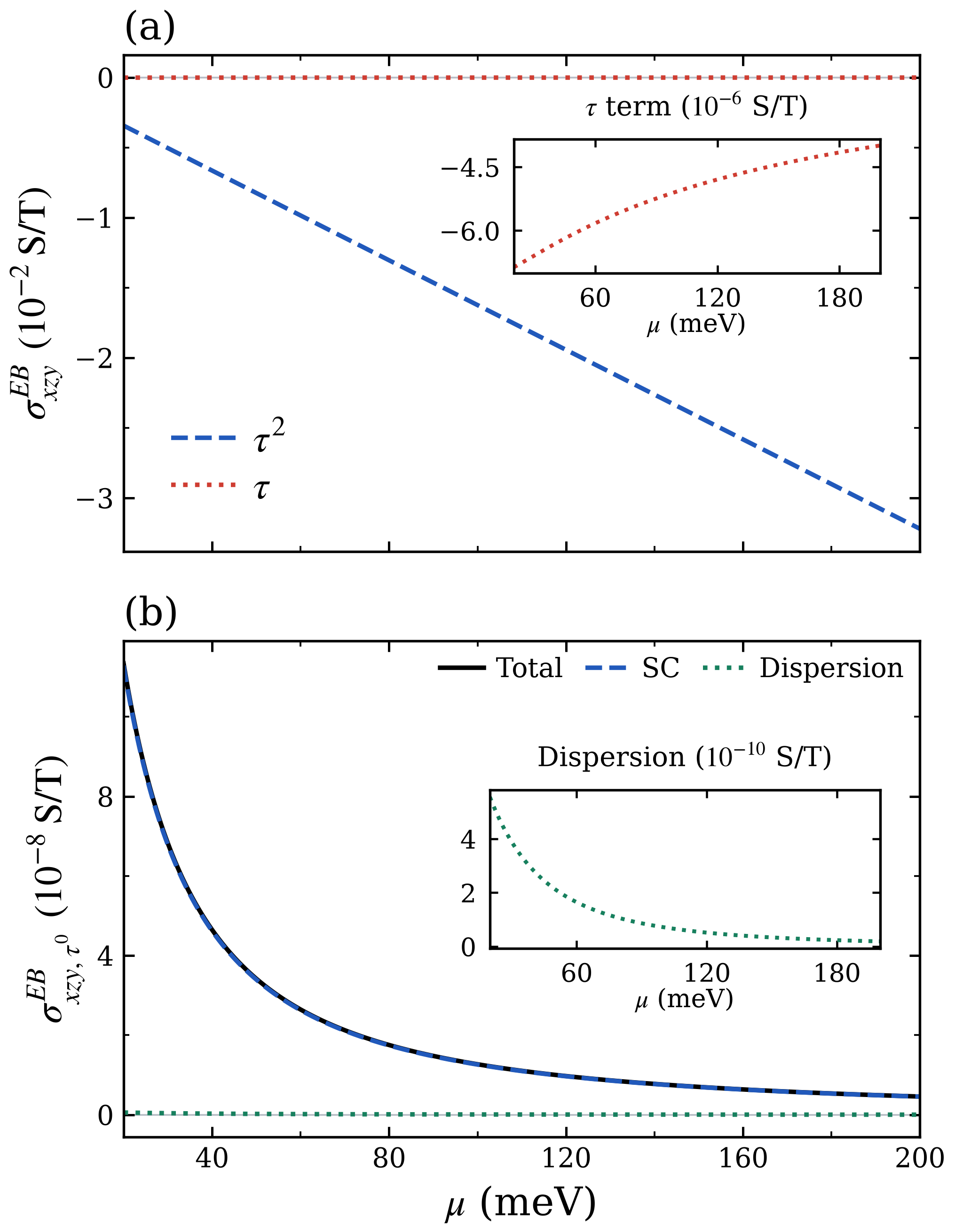}\caption{EB conductivities as functions of the chemical potential in the 2D
$d$-wave altermagnets. (a) EB contributions at order $\tau^{2}$
(blue dashed line) and order $\tau$ (red dotted line), with the inset
showing an enlarged view of the conductivity at order $\tau$. (b)
EB conductivity at order $\tau^{0}$, including the semiclassical
contribution (SC, blue dashed line) and the pure band-dispersion term
(Dispersion, green dotted line), with the inset showing an enlarged
view of the pure band-dispersion term. The parameters are $t=320\mathrm{meV\cdot nm^{2}}$,
$J=256\mathrm{meV\cdot nm^{2}}$, $\lambda=40\mathrm{meV\cdot nm}$,
$T=10\mathrm{K}$, and $\tau=1\mathrm{ps}$. }\label{fig:dwave}
\end{figure}

The first EE row in Table~\ref{tab:compare} summarizes the Berry-connection
polarizability contributions in semiclassical wave-packet theory~\citep{GaoY2014PRL,GaoY2019FP}
and the Liouville equation~\citep{JiaJ2024PRB,KaplanD2024PRL,DasK2023PRB},
with differences in the coefficients $c_{1},c_{2}$ involving field-induced
energy corrections, corrections to the equilibrium distribution function,
and the treatment of relaxation. With consistent conventions for the
charge and geometric quantities, the semiclassical result corresponds
to $(c_{1},c_{2})=(1,2)$ \citep{GaoY2014PRL,GaoY2019FP}, in which
the contributions from the group velocity and the equilibrium distribution
function induced by the second-order energy correction cancel, yielding
a pure Hall response. Both Ref.~\citep{JiaJ2024PRB} and Ref.~\citep{KaplanD2024PRL}
use an equilibrium distribution function without external-field corrections
and solve the Boltzmann equation within the relaxation-time approximation,
thereby retaining the electric-field correction to the group velocity.
Ref.~\citep{JiaJ2024PRB} determines the energy correction from the
wave-packet dynamics, whereas Ref.~\citep{KaplanD2024PRL} constructs
it from the field-induced positional shift. The two approaches use
different second-order energy corrections and yield $(1,1)$ and $(1,4)$,
respectively, as reflected in the different weights of the $\upsilon^{a}_{n}G^{bc}_{n}$
term in Table~\ref{tab:compare}.

The influence of the treatment of relaxation can be further compared
through theories based on the Liouville equation. Ref.~\citep{JiaJ2024PRB}
establishes a correspondence between the two descriptions by using
an adiabatic factor together with the semiclassical results in the
relaxation-time approximation to handle the dc divergent terms. They
also consider a scheme in which a phenomenological relaxation term
is added directly to the Liouville equation, and find that it changes
some second-order contributions, leading to differences from the semiclassical
results. Ref. \citep{DasK2023PRB} takes the adiabatic-factor parameter
to be $1/\tau$, yielding obtain $(c_{1},c_{2})=(2,1)$.

Thus, different schemes for field-induced energy corrections, deviations
from the equilibrium distribution function, and the treatment of relaxation
yield different coefficients $c_{1},c_{2}$. A Hall structure is obtained
when $c_{2}=2c_{1}$, while other combinations of coefficients allow
dissipative conductivity contributions. These differences indicate
that $\tau^{0}$ scaling guarantees neither independence of the conductivity
from the treatment of relaxation nor a pure Hall tensor structure~\citep{UlrichY2026PRB,GuoZ2026PRL}.

The second EE row in Table~\ref{tab:compare} lists our results.
This row retains the Berry-connection polarizability combination with
$(c_{1},c_{2})=(1,2)$ \citep{GaoY2014PRL} and adds two independent
terms: a single-band quantum-metric gradient and a pure band-dispersion
term. These additional structures cannot be obtained by adjusting
$c_{1},c_{2}$. The additional contribution is denoted by $\Delta\sigma=\sigma^{\mathrm{GF}}-\sigma^{\mathrm{SC}}$,
where $\sigma^{\mathrm{GF}}$ denotes the result obtained here using
the Green’s-function method, and $\sigma^{\mathrm{SC}}$ refers to
the semiclassical results ~\citep{GaoY2014PRL,GaoY2019FP}. The additional
EE contribution is 
\begin{equation}
\Delta\sigma^{EE,\tau^{0}}_{abc}=\frac{e^{3}}{2\hbar}\sum^{\boldsymbol{k}}_{n}\left(\frac{1}{12}f^{(2)}_{n,\boldsymbol{k}}\partial_{abc}\varepsilon_{n,\boldsymbol{k}}-f^{(1)}_{n,\boldsymbol{k}}\partial_{a}g^{bc}_{n}\right),
\end{equation}
where the pure band-dispersion term corresponds to the third derivative
of the energy and the quantum-geometric term corresponds to the single-band
quantum-metric gradient. The single-band quantum-metric gradient term
agrees with the corresponding term in the Green’s-function results
of Refs.~\citep{UlrichY2026PRB,ShibataJ2026PRB}. The third EE row
in Table~\ref{tab:compare} presents the open-system results~\citep{GuoZ2026PRL}.
Both its quantum-geometric and pure band-dispersion terms at order
$\tau^{0}$ differ from our Green’s-function result by an overall
factor of $2$. This difference does not arise from different dissipative
physics but from different normalization conventions for symmetrizing
the external-field indices: The recent work \citep{GuoZ2026PRL} directly
adds the input-permutation contribution $\ensuremath{(b,\omega_{1})\leftrightarrow(c,\omega_{2})}$
in their derivation without introducing the factor $1/2$, rendering
their conductivity twice the normalized standard dc conductivity.
We instead adopt the normalized symmetrization convention $\Pi^{\mathrm{sym}}_{abc}(1,2)=\frac{1}{2}[\Pi^{(2)}_{abc}(1,2)+\Pi^{(2)}_{acb}(2,1)]$,
thereby maintaining consistency with the coefficients in the semiclassical
result. Once this overall factor is made consistent, the EE conductivity
obtained here in the constant self-energy broadening approximation
agrees exactly with the result of that open-system model. Therefore,
such overall normalization differences arising from symmetrization
conventions must be distinguished from changes in the relative weights
of terms caused by different microscopic dissipation mechanisms.

The two EB rows in Table~\ref{tab:compare} use the semiclassical
wave-packet results~\citep{GaoY2014PRL,GaoY2019FP}, as a reference
to identify geometric and pure band-dispersion contributions. The
geometric terms in both results contain the magnetic-field-induced
positional shift coefficient and the coupling between the Berry curvature
and the orbital magnetic moment. We list separately the additional
term determined solely by the energy spectrum as follows 
\begin{equation}
\Delta\sigma^{EB,\tau^{0}}_{abc}=\frac{1}{48}e^{3}\hbar^{2}\epsilon_{bdf}\sum^{\boldsymbol{k}}_{n}f^{(2)}_{n,\boldsymbol{k}}\left(h^{ad}_{n}h^{cf}_{n}-h^{af}_{n}h^{cd}_{n}\right).
\end{equation}

Remarkably, in the weak impurity-scattering limit, although the pure
band-dispersion terms in EE and EB behave differently under Hall projection,
they can be determined in a uniform way from the corresponding conductivities
at order $\tau^{2}$. We denote the pure band-dispersion contribution
at order $\tau^{0}$ for EE or EB by $\sigma^{EE/EB,\tau^{0}}_{abc,\mathrm{dis}}$.
At fixed temperature, relaxation time, and band parameters, the chain
rule gives $\frac{\partial^{2}f(\varepsilon_{n,\boldsymbol{k}}-\mu)}{\partial\mu^{2}}=\frac{\partial^{2}f(\varepsilon_{n,\boldsymbol{k}}-\mu)}{\partial\varepsilon^{2}_{n,\boldsymbol{k}}},$
where $\mu$ is the chemical potential. The two pure band-dispersion
terms $\sigma^{EE/EB,\tau^{0}}_{\mathrm{dis,abc}}$ share the same
momentum-integration kernels with the corresponding conductivities
at order $\tau^{2}$, and hence

\begin{equation}
\sigma^{EE/EB,\tau^{0}}_{\mathrm{dis\mathrm{,abc}}}=\frac{\hbar^{2}}{24\tau^{2}}\frac{\partial^{2}}{\partial\mu^{2}}\sigma^{EE/EB,\tau^{2}}_{abc}.\label{eq:der}
\end{equation}
This relation applies solely to the pure band-dispersion term and
cannot be applied to the entire additional EE contribution $\Delta\sigma^{EE,\tau^{0}}_{abc}$,
which includes the quantum-metric gradient. Eq.~(\ref{eq:der}) involving
the second derivative with respect to the chemical potential holds
at fixed temperature, relaxation time, and band parameters. If these
parameters change drastically as filling varies, the relation no longer
holds. Therefore, under the above conditions, the magnitude and sign
of the pure band-dispersion contribution are determined by the curvature
of the conductivity at order $\tau^{2}$ as a function of the chemical
potential. The pure band-dispersion term can be significantly enhanced
in regions where the slope of the conductivity at order $\tau^{2}$
varies rapidly, such as near band edges, in particular with the Van
Hove singularity. In the next section, we shall quantitatively evaluate
the pure band-dispersion contribution in two presentative models.

\section{Examples}\label{sec:Examples}

To assess the role of the pure band-dispersion terms in the EE and
EB conductivities at order $\tau^{0}$, we compare their contributions
with those of the quantum-geometric terms in 2D $d$-wave altermagnet
and tilted Dirac models. Taking the electric field along the y direction
and the magnetic field along the z direction, we calculate the current-density
component 
\begin{equation}
j^{\left(2\right)}_{x}=\sigma^{EE}_{xyy}E^{2}_{y}+\sigma^{EB}_{xzy}B_{z}E_{y}.
\end{equation}

\subsubsection{d-wave altermagnets}

The altermagnets, new kind of collinear antiferromagnet with zero
magnetization, has the momentum-dependent spin-splitting Fermi surface,
giving rise to a serial of striking quantum phenomena \citep{Smejkal2022PRX}.
Here we adopt the 2D two-band $d$-wave altermagnets with Rashba spin
orbit coupling~\citep{FangY2024PRL,LiD2026CPL,Xiang2026PRB,Li2026PRB,Dong2026PRL,Ezawa2026PRB},
whose could be realized in candidate materials such as $\mathrm{Ru}\mathrm{O_{2}}$
and $\mathrm{K}\mathrm{V}\mathrm{Se}\mathrm{O}$ \citep{Bai2024AFM,Xiao2026SCPMA}
\begin{equation}
H_{\mathrm{A}}(\boldsymbol{k})=tk^{2}+Jk_{x}k_{y}\sigma_{z}+\lambda(k_{x}\sigma_{y}-k_{y}\sigma_{x}),
\end{equation}
 where $\boldsymbol{\sigma}$ are Pauli matrices acting in spin space,
$J$ controls the $d$-wave altermagnetic exchange splitting, $\lambda$
denotes the Rashba spin-orbit coupling for spatial inversion breaking
at the interfaces or surfaces, and the band dispersion is $\varepsilon_{\pm}=tk^{2}\pm\sqrt{J^{2}k^{2}_{x}k^{2}_{y}+\lambda^{2}k^{2}}$.

This model has twofold rotational symmetry $C_{2z}$ about the $z$
axis. This operation reverses both the in-plane current and electric
field while leaving $B_{z}$ unchanged. Consequently, this symmetry
forces all EE conductivities with in-plane current and electric-field
indices to vanish, whereas EB conductivities are allowed to be nonzero.
We focus below on the component $\sigma^{EB}_{xzy}$, whose contributions
at orders $\tau^{2}$ and $\tau^{0}$ are antisymmetric in the current
and electric-field indices and constitute Hall responses, whereas
the contribution at order $\tau$ is symmetric in these indices and
corresponds to a transverse dissipative component. 
\begin{figure}[H]
\centering
\begin{centering}
\includegraphics[scale=0.9]{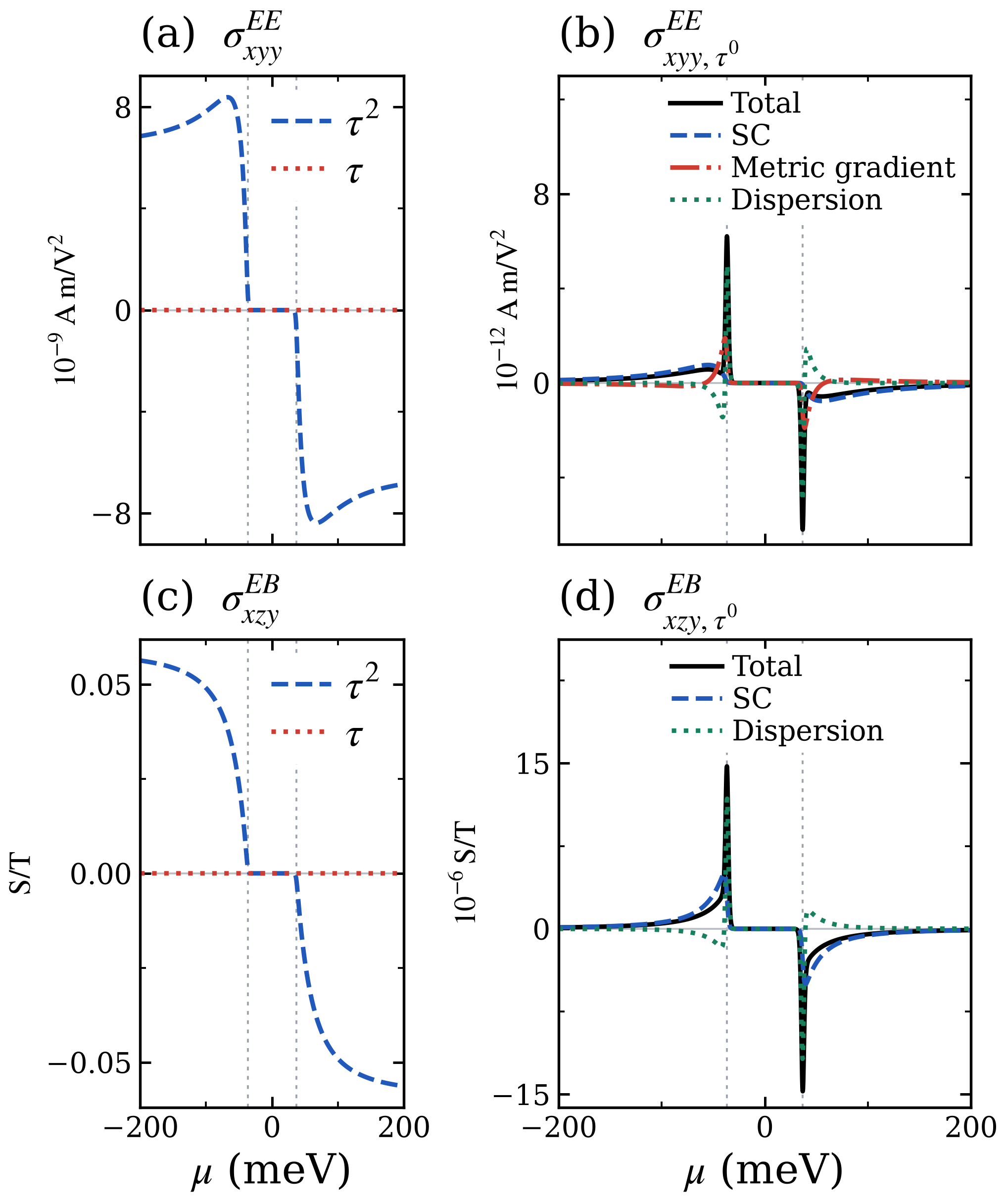}
\par\end{centering}
\caption{EE and EB conductivities as functions of the chemical potential in
the 2D tilted Dirac model. (a) and (c) Contributions at order $\tau^{2}$
(blue dashed lines) and order $\tau$ (red dotted lines) for EE and
EB, respectively. (b) EE conductivity at order $\tau^{0}$, including
the semiclassical contribution (SC, blue dashed line), the quantum-metric-gradient
term (Metric gradient, red dash-dotted line), and the pure band-dispersion
term (Dispersion, green dotted line). (d) EB conductivity at order
$\tau^{0}$, including the semiclassical contribution (SC, blue dashed
line) and the pure band-dispersion term (Dispersion, green dotted
line). The black solid lines denote the total conductivities. The
two gray vertical dashed lines mark the band edges, respectively.
The parameters are $\upsilon=10^{6}\mathrm{m/s}$, $w/\upsilon=0.4$,
$M=40\mathrm{meV}$, $T=10\mathrm{K}$, and $\tau=1\mathrm{ps}$.}\label{fig:Dirac}
\end{figure}

Figure~\ref{fig:dwave}(a) shows the evolution of the ordinary Hall
conductivity at order $\tau^{2}$ and the contribution at order $\tau$
with chemical potential $\mu$. In the limit of vanishing spin-orbit
coupling, $\lambda\rightarrow0$, the dispersion is reduced to be
$\varepsilon_{\pm}=tk^{2}\pm Jk_{x}k_{y}$. Since the density of states
of 2D parabolic bands is independent of energy, the ordinary Hall
conductivity is proportional to the carrier density. At zero temperature,
the carrier density increases linearly with the chemical potential,
so that $\sigma^{EB,\tau^{2}}_{xzy}$ is strictly proportional to
$\mu$ and its second derivative with respect to the chemical potential
vanishes. With finite Rashba coupling $\lambda$, the bands deviate
from a strictly parabolic form. Nevertheless, as shown in Fig.~\ref{fig:dwave}(a),
over the filling range considered, the ordinary Hall conductivity
remains negative and its magnitude still increases approximately linearly
with $\mu$; It far exceeds the dissipative contribution at order
$\tau$, which is also negative and decreases monotonically in magnitude
as $\mu$ increases, as shown in the inset.

Figure~\ref{fig:dwave}(b) directly compares the semiclassical quantum-geometric
and pure band-dispersion contributions at order $\tau^{0}$. Both
terms are positive and decrease with increasing chemical potential,
but the magnitude of the pure band-dispersion term is approximately
two orders of magnitude smaller than that of the semiclassical term,
so that the total conductivity at order $\tau^{0}$ nearly coincides
with the semiclassical result. This result can be explained by Eq.~(\ref{eq:der}):
the pure band-dispersion contribution depends on the curvature of
the ordinary Hall conductivity as a function of chemical potential,
rather than on its magnitude. Thus, although the ordinary Hall background
at order $\tau^{2}$ is large in this range, the approximately linear
behavior associated with the nearly parabolic dispersion strongly
suppresses the pure band-dispersion term. The dominance of the quantum-geometric
term applies only to the separated contribution at order $\tau^{0}$,
while the full EB response remains dominated by the ordinary Hall
background at order $\tau^{2}$. This model shows that, even though
the pure band-dispersion term survives the Hall projection, it can
still be strongly suppressed in filling ranges with small curvature.
The situation is markedly different in regions where the curvature
changes rapidly, such as near band edges, as illustrated below by
comparison with the 2D tilted Dirac model.

\subsubsection{2D tilted Dirac model}

We next consider the four-band $PT$-symmetric Dirac model~\citep{LiuH2021PRL}
such as for the antiferromagnetic Dirac semimetals 
\begin{equation}
H_{\mathrm{D}}(\boldsymbol{k})=\hbar wk_{x}+\hbar\upsilon k_{x}\tau_{x}+\hbar\upsilon k_{y}\tau_{y}\sigma_{x}+M\tau_{z},
\end{equation}
where $\boldsymbol{\tau}$ and $\boldsymbol{\sigma}$ are Pauli matrices
acting in two respective two-level spaces, and $\tau_{y}\sigma_{x}$
denotes the tensor product $\tau_{y}\otimes\sigma_{x}$. $w$ controls
the tilt of the Dirac cone and breaks the particle-hole symmetry,
breaking spatial inversion $P$ and time reversal $T$ individually
while preserving their combined symmetry $PT$. The band dispersion
is $\varepsilon_{\pm}=\hbar wk_{x}\pm\sqrt{\hbar^{2}\upsilon^{2}k^{2}+M^{2}}$
with $k=\sqrt{k^{2}_{x}+k^{2}_{y}}$.

Since $[H_{\mathrm{D}},I_{\tau}\otimes\sigma_{x}]=0$, we choose the
eigenstates of $\sigma_{x}$ ($\ensuremath{s=\pm1}$) as the basis
within each doubly degenerate energy level, decomposing the Hamiltonian
into two uncoupled two-band blocks. Therefore, the total conductivity
of the four-band system is exactly equal to the sum of the conductivities
of the two two-band blocks and can be calculated by directly applying
the expressions for nondegenerate bands in Secs.~\ref{subsec:EE}
and~\ref{subsec:EB}. The two blocks satisfy $H_{-}(\boldsymbol{k})=H^{*}_{+}(\boldsymbol{k})$
and have identical band dispersions and group velocities, whereas
their Berry curvatures and orbital magnetic moments have opposite
signs. Upon summing over the two blocks, the contributions to EE and
EB at order $\tau$ cancel exactly, whereas the contributions at orders
$\tau^{2}$ and $\tau^{0}$ add with the same sign. This model therefore
facilitates a comparison of the relative magnitudes of the geometric
and pure band-dispersion terms at order $\tau^{0}$.

The EE and EB conductivities in this model are shown in Fig.~\ref{fig:Dirac}.
Figure~\ref{fig:Dirac}(a) shows the nonlinear Drude conductivity
of EE, which exhibits broad peaks with opposite signs on the electron
and hole sides. Figure~\ref{fig:Dirac}(b) shows the transverse component
$\sigma^{EE,\tau^{0}}_{xyy}$. Compared with the semiclassical result,
the additional term $\Delta\sigma^{EE,\tau^{0}}_{xyy}$ produces sharp
peaks near the band edges and cancels against the semiclassical contribution
deeper inside the bands. This additional term contains both quantum-metric-gradient
and pure band-dispersion contributions, which are shown separately
in the figure, with the conductivity peaks mainly attributable to
the pure band-dispersion term. According to the tensor decomposition
in Sec.~\ref{subsec:EE}, the pure band-dispersion part vanishes
after the nonlinear Hall projection, although $\sigma^{EE,\tau^{0}}_{xyy}$
alone can still contain this part.

Figure~\ref{fig:Dirac}(c) shows the ordinary Hall conductivity proportional
to EB, which is nearly zero in the gap and has opposite signs on the
electron and hole sides. In Fig.~\ref{fig:Dirac}(d), the additional
contribution arises solely from pure band dispersion. For the chosen
parameters, this term adds to the semiclassical geometric term with
the same sign near the band edges and can dominate the Hall peaks
at order $\tau^{0}$, underscoring the significant role of the pure
band-dispersion term. As the chemical potential moves further into
the bands, the two terms have opposite signs and partially cancel.

The enhancement near the band edges can be explained directly by Eq.~(\ref{eq:der}).
In Figs.~\ref{fig:Dirac}(a) and (c), as the chemical potential moves
from the gap into the conduction band, the slope of the conductivity
curve changes from nearly zero to negative, so that the pure band-dispersion
term forms a negative peak near the conduction-band minimum. As the
chemical potential moves from the valence band into the gap, the slope
returns to nearly zero, corresponding to a positive peak near the
valence-band maximum.

The above comparison shows that the pure band-dispersion term can
dominate the EB Hall response at order $\tau^{0}$ in this model for
the chosen parameters. This does not imply that it dominates the full
EB conductivity, which also contains the ordinary Hall background
at order $\tau^{2}$ shown in Fig.~\ref{fig:Dirac}(c). Therefore,
the pure band-dispersion contribution must still be assessed when
extracting quantum-geometric information from the separated signal
at order $\tau^{0}$. In reality, separating contributions with different
relaxation-time scalings in actual measurements requires consideration
of the specific scattering conditions.

\section{Conclusions and discussions}

In summary, we adopt the Matsubara Green's functions method and derived
the EE and EB dc conductivities of multiband Bloch systems in the
weak impurity-scattering limit with constant broadening. We extracted
the contributions including the intrinsic and extrinsic parts against
the powers of the relaxation time and carefully compared with main
previous results from both semiclassical and quantum formalisms. Notably,
we found an intrinsic EB response that is determined by products of
inverse effective-mass tensors of electrons near the Fermi surface
that can be enhanced by large density of states such as near the band
edge with Van Hove singularity. In addition, we calculated the EE-
and EB-type Hall conductivities in the 2D $d$-wave altermagnets and
tilted Dirac fermions and analyzed the roles of distinct quantum geometric
quantities.

In this work, we adopt a constant imaginary part of the self-energy
that is independent of energy and momentum and neglect impurity vertex
corrections. In real disordered crystals, both the energy-dependent
scattering rate induced by impurity scattering and impurity vertex
corrections may modify the relative weights of the geometric and pure
band-dispersion terms and the chemical-potential derivative relation,
warranting further investigation~\citep{DuZZ2019NC,Gong2026PRX,yang2026}.
In addition, the present derivation could be straightforwardly extended
to the electromagnetic responses associated with multiple state quantum
geometry of Bloch electrons \citep{Avdoshkin2025PRL,Mehraeen2025PRL}.

The authors thanks Y. Gao for useful discussions. This work was financially
supported by the National Key R\&D Program of the MOST of China (Grant
No. 2024YFA1611300), the National Natural Science Foundation of China
(Grant No. 12574059), HFIPS Director’s Fund (Grant No. BJPY2023B05),
Anhui Provincial Major S\&T Project (s202305a12020005) and the Basic
Research Program of the Chinese Academy of Sciences Based on Major
Scientific Infrastructures (Grant No. JZHKYPT-2021-08) and the High
Magnetic Field Laboratory of Anhui Province under contract No. AHHM-FX-2020-02.

\bibliographystyle{apsrev4-2}
\bibliography{NLHE_2026}

\end{document}